\RequirePackage{iftex}
\ifpdf
  \RequirePackage{graphicx}
  \expandafter\def\csname opt@graphicx.sty\endcsname{dvipdfmx}
\fi
\documentclass{jps-cp}
\usepackage{mathptmx}   
\usepackage{textcomp}
\usepackage{amssymb}    
\makeatletter
\newcommand\astable{\def\@captype{table}}    
\newcommand\asfigure{\def\@captype{figure}}  
\makeatother

\newcommand{\kHg}{$\kappa$-(ET)$_{4}$Hg$_{3-\delta}$Br$_{8}$}

\title{Morphology-Dependent Inhomogeneous Superconducting Shielding in $\kappa$-(ET)$_4$Hg$_{3-\delta}$Br$_8$ Single Crystals}

\author{Ishana V. \textsc{Tupe}$^{1}$, Aulia A. \textsc{Firdaus}$^{2}$, Arifa D. \textsc{Agustin}$^{2,3}$, Tsukasa \textsc{Takahashi}$^{2}$, Yasuyuki \textsc{Ishii}$^{2}$, Hiromi \textsc{Taniguchi}$^{4}$, and Dita P. \textsc{Sari}$^{1,2,3*}$}

\inst{$^1$Innovative Global Program, Shibaura Institute of Technology (SIT), Saitama 337-8570, Japan\\
$^2$Graduate School of Engineering and Science, SIT, Tokyo 135-8548, Japan\\
$^3$Nuclear Structure Research Group, RIKEN Nishina Center, Wako 351-0198, Japan\\
$^4$Graduate School of Science and Engineering, Saitama University, Saitama 338-8570, Japan}

\email{dita@shibaura-it.ac.jp}

\recdate{September 24, 2026}

\abst{\kHg\ is an organic superconductor in which superconductivity emerges from a hole-doped quantum-spin-liquid state, with the doping level set by the non-stoichiometric, incommensurate Hg sublattice. We show that crystals grown in the same batch fall into two reproducible morphologies, nearly rhombic type-A crystals (length-to-width ratio $L/W \approx 1.0$--$1.2$) and elongated type-B crystals ($L/W \approx 1.2$--$1.6$), which differ markedly in their superconducting response. After demagnetization correction, the zero-field-cooled shielding fraction at 2~K reaches $\sim$80\% in type-B crystals, whose diamagnetism sets in at 4.6~K, but only $\sim$30\% in type-A crystals, whose diamagnetism sets in at 3.2~K. The difference persists when the two types are compared at the same reduced temperature. The two morphologies appear to correspond to the monoclinic and pseudo-orthorhombic forms of this compound, and crystal morphology provides a practical, non-destructive proxy for its superconducting quality.}

\kword{organic superconductor, doped spin liquid, $\kappa$-(ET)$_4$Hg$_{3-\delta}$Br$_8$, crystal morphology, Meissner effect, demagnetization}

\begin{document}
\maketitle

\section{Introduction}
The layered organic conductor \kHg\ ($\kappa$-HgBr), where ET denotes bis(ethylene\-dithio)\-tetra\-thia\-fulvalene, has a non-stoichiometric anion layer in which the Hg chains form a sublattice incommensurate with the ET lattice~\cite{Lyubovskaya1987}. The resulting deficiency $\delta \approx 0.11$ hole-dopes the half-filled dimer band by about 11\%~\cite{Lyubovskaya1987,Taniguchi2007}. $\kappa$-HgBr has been discussed as a doped quantum spin liquid with non-Fermi-liquid transport, and its superconductivity ($T_\mathrm{c} \approx 4$~K) evolves under pressure through a Mott-driven BEC--BCS crossover~\cite{Oike2015,Oike2017,Suzuki2022,Oike2024}.

Because the doping level is fixed by the Hg content, the electronic state of $\kappa$-HgBr is expected to be sensitive to small variations in stoichiometry between crystals. Previous studies have mostly assumed the nominal composition $\kappa$-(ET)$_4$Hg$_{2.89}$Br$_8$, although two crystallographic forms have been reported~\cite{Li1998}. In our own SQUID and $\mu$SR measurements, the superconducting response varied strongly from crystal to crystal~\cite{Sari2023JPCS,Sari2023SSP}. In this work we test whether crystal morphology, which is readily identified under an optical microscope, can serve as an indicator of Hg content and superconducting quality.

\section{Experimental}

\begin{figure}[!tbp]
  \centering
  \includegraphics[width=1\linewidth]{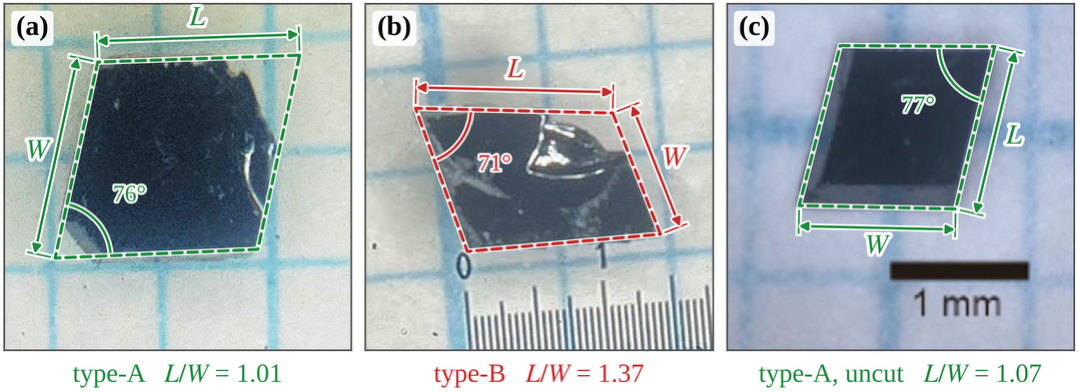}
\caption{(Color online) Optical images of the (a) type-A and (b) type-B crystals used for the magnetization measurements, and (c) an uncut type-A crystal, reproduced from Fig.~6(a) of Ref.~\cite{Oike2024}. Dashed lines extend the intact edges to the full parallelogram of the $bc$ face; $L$ and $W$ are its two adjacent sides, and the acute angle is indicated.}
\label{fig1}
\end{figure}
Single crystals of $\kappa$-HgBr were grown electrochemically at Saitama University and SIT following Ref.~\cite{Oike2024}. Crystals from the same batch were classified by the aspect ratio of their largest face, the conducting $bc$ plane. This face is a parallelogram (Fig.~\ref{fig1}); $L$ and $W$ denote the lengths of its two adjacent sides ($L \ge W$), measured along the intact edges and extended across corners that were cut or broken during handling. Type-A crystals are nearly rhombic ($L/W \approx 1.0$--$1.2$), whereas type-B crystals are elongated ($L/W \approx 1.2$--$1.6$); both appear reproducibly across growth batches. The acute angle of the face, 71--77$^\circ$ for both types, agrees with $2\arctan(b/c) = 75.4^\circ$ for edges along $\langle 011\rangle$, and the in-plane lattice parameters of the two types agree within 0.3\%~\cite{Sari2026companion}; the types are therefore distinguished by $L/W$ rather than by the facet angles. Elemental composition was determined by SEM-EDX (JEOL JSM-IT510).

Magnetization was measured with a SQUID magnetometer (Quantum Design MPMS-XL) with the field perpendicular to the $bc$ plane~\cite{Sari2023SSP}. The crystals used for Figs.~\ref{fig3} and \ref{fig4} are shown in Figs.~\ref{fig1}(a) and \ref{fig1}(b); they weighed 2.26~mg (type-A) and 1.45~mg (type-B), with thicknesses of $\approx 0.28$ and 0.26~mm. Cut or broken corners do not affect these bulk measurements. The onset temperatures were reproduced on additional crystals of each type. The magnetic moment $m$ was recorded between 2 and 6~K in zero-field-cooled (ZFC) and field-cooled (FC) modes at $|H_\mathrm{app}| = 1$--$2.4$~Oe. Before each run, the residual field of the magnet was determined as the field at which the ZFC and FC curves show no superconducting response ($-0.7$~Oe), and the applied fields were corrected accordingly. $M(H)$ loops were measured at 2~K over $\pm 500$~Oe. The measured volume susceptibility is
\begin{equation}
\chi_\mathrm{meas} = \frac{m}{V H_\mathrm{app}},
\end{equation}
where $V$ was obtained from the mass and the X-ray density~\cite{Lyubovskaya1987,Sari2026companion}. For a thin plate in a perpendicular field, the intrinsic susceptibility is
\begin{equation}
\chi_\mathrm{int} = \frac{\chi_\mathrm{meas}}{1 - 4\pi N \chi_\mathrm{meas}},
\label{eq:int}
\end{equation}
where $N$ is the demagnetization factor~\cite{Prozorov2018}, estimated from the thickness-to-width ratio of each plate as 0.781 (type-A) and 0.786 (type-B); $4\pi\chi_\mathrm{int} = -1$ corresponds to complete flux exclusion. We also show the apparent shielding response $4\pi\chi_\mathrm{app} = 4\pi(1-N)\,m/(VH_\mathrm{app})$.

\section{Results}
\subsection{Composition}

\begin{figure}[!tbp]
  \astable
  \caption{EDX composition of the four crystals. $\mu_\mathrm{Br}$ and $\mu_\mathrm{Hg}$ are weighted spot averages (at.\%). These crystals differ from those used for the magnetization measurements.}
\label{tab1}
  \centering
  \small
\begin{tabular}{lccccc}
\hline\hline
Crystal & $n$ & $\mu_\mathrm{Br}$ & $\mu_\mathrm{Hg}$ & $x_\mathrm{EDX}$ & $\delta$ \\
\hline
A1 (type-A) & 25 & $7.22 \pm 0.19$ & $2.38 \pm 0.07$ & $2.64 \pm 0.15$ & 0.36 \\
A2 (type-A) & 15 & $6.14 \pm 0.09$ & $2.12 \pm 0.02$ & $2.77 \pm 0.06$ & 0.23 \\
B1 (type-B) & 15 & $5.47 \pm 0.05$ & $1.79 \pm 0.02$ & $2.62 \pm 0.06$ & 0.38 \\
B2 (type-B) & 10 & $5.89 \pm 0.04$ & $1.89 \pm 0.02$ & $2.57 \pm 0.04$ & 0.43 \\
\hline\hline
\end{tabular}

  \vspace{10pt}
  \asfigure
  \includegraphics[width=8.9cm]{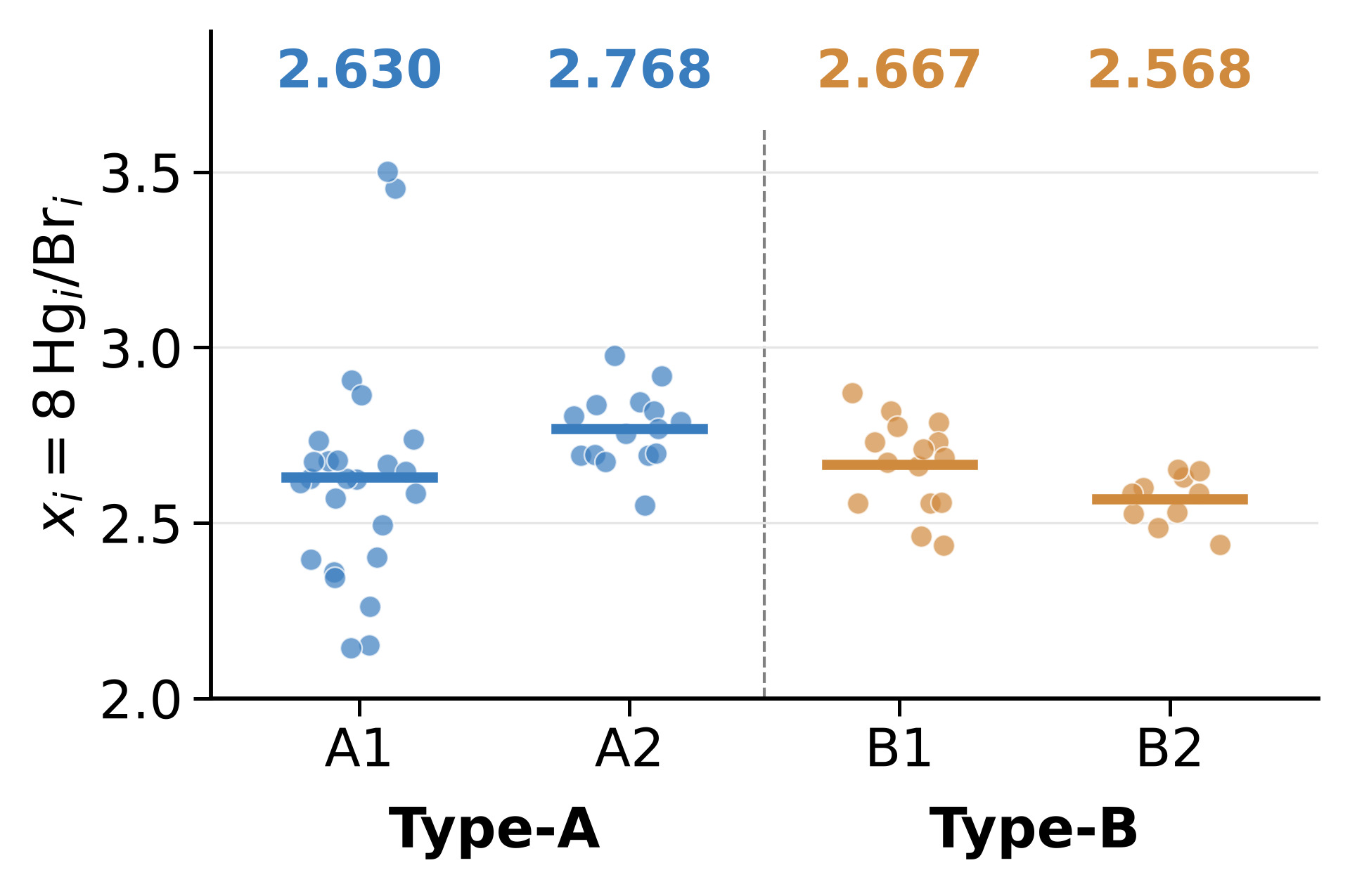}
\caption{(Color online) Spot-resolved Hg content $x_i = 8\,\mathrm{Hg}_i/\mathrm{Br}_i$ from SEM-EDX for the type-A (A1, A2) and type-B (B1, B2) crystals. Bars and numbers give the unweighted spot means.}
\label{fig2}
\end{figure}

The Hg content was determined on two crystals of each morphology (A1, A2, B1 and B2), which differ from the crystals used for the magnetization measurements, at $n = 25$, 15, 15 and 10 spots, respectively. The Br and Hg atomic percentages were averaged with inverse-variance weights (uncertainty scaled by the Birge ratio), and the Hg content was obtained as $x_\mathrm{EDX} = 8\mu_\mathrm{Hg}/\mu_\mathrm{Br}$; normalizing to Br avoids the overlap of the Hg $M$ and S $K$ lines.

The results are listed in Table~\ref{tab1} and Fig.~\ref{fig2}. The two type-B crystals are homogeneous and mutually consistent, with $x_\mathrm{EDX} = 2.62 \pm 0.06$ and $2.57 \pm 0.04$. Crystal A2 is equally homogeneous but richer in Hg ($2.77 \pm 0.06$), whereas the spot values of A1 scatter from about 2.1 to 3.5, reflecting surface inhomogeneity or topography. Averaged over the two crystals of each type, $x_\mathrm{EDX} = 2.70 \pm 0.08$ (type-A) and $2.60 \pm 0.04$ (type-B). All values lie below the crystallographic $x = 2.89$~\cite{Lyubovskaya1987}; since EDX is surface sensitive and standardless, only the comparison is meaningful: it indicates a lower Hg content in type-B and a larger inhomogeneity in type-A crystals. Raman spectroscopy~\cite{Yamamoto2005} gives closer effective values, 2.972 and 2.937 ($\pm 0.016$)~\cite{Sari2026companion}, so the relation to the bulk carrier density remains open.

\subsection{Temperature dependence of the susceptibility}

\begin{figure}[!tbp]
  \centering
  \includegraphics[width=1\linewidth]{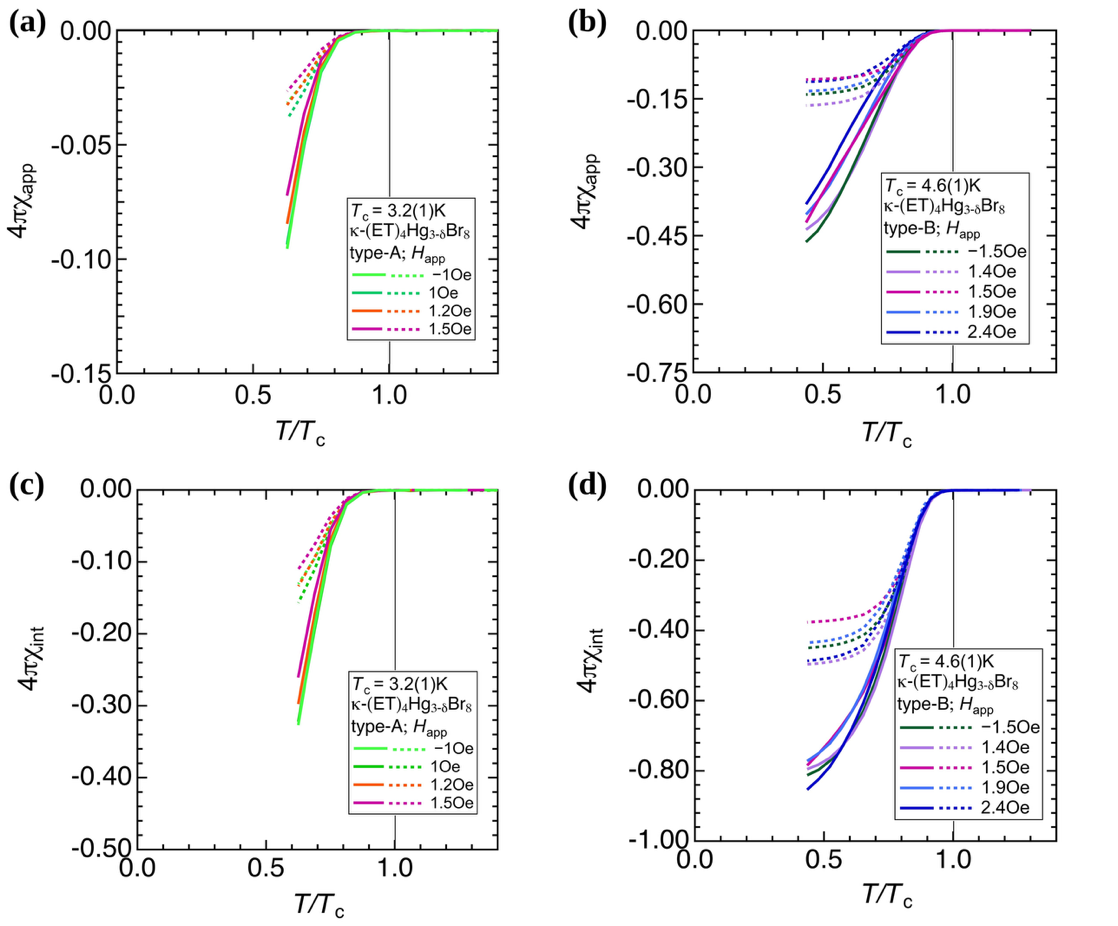}
\caption{(Color online) (a), (b) Apparent shielding response $4\pi\chi_\mathrm{app}$ and (c), (d) intrinsic susceptibility $4\pi\chi_\mathrm{int}$ [Eq.~(\ref{eq:int})] of the type-A [(a), (c)] and type-B [(b), (d)] crystals as a function of $T/T_\mathrm{c}$. Solid and dotted lines denote ZFC and FC data at the applied fields indicated.}
\label{fig3}
\end{figure}
Figure~\ref{fig3} shows the apparent [(a), (b)] and intrinsic [(c), (d)] susceptibilities as a function of the reduced temperature $T/T_\mathrm{c}$, where $T_\mathrm{c}$ is defined as the onset of the diamagnetic magnetization. The type-B crystal becomes diamagnetic at $T_\mathrm{c} = 4.6(1)$~K (the commonly quoted 4.3~K is the resistive midpoint~\cite{Lyubovskaya1987}), in agreement with our earlier report~\cite{Sari2023JPCS}. Its ZFC $4\pi\chi_\mathrm{int}$ reaches $-0.77$ to $-0.86$ at 2~K, i.e., about 80\% of full shielding, and the FC (Meissner) signal saturates at $-0.4$ to $-0.5$.

The type-A crystal becomes diamagnetic only below $T_\mathrm{c} = 3.2(1)$~K, and its response at 2~K is about three times smaller: $4\pi\chi_\mathrm{int} = -0.26$ to $-0.33$ (ZFC) and $-0.11$ to $-0.16$ (FC); the ZFC curve is still steep at 2~K. Since 2~K corresponds to $T/T_\mathrm{c} \approx 0.62$ for type-A but 0.43 for type-B, part of this difference reflects the reduced temperature. At the same $T/T_\mathrm{c} \approx 0.62$, however, type-B still shows $4\pi\chi_\mathrm{int} \approx -0.77$ to $-0.85$ (ZFC) and $-0.37$ to $-0.49$ (FC), two to three times larger than type-A. Because $N$ is nearly identical for the two crystals, the difference is not a geometric artifact; the uncorrected $4\pi\chi_\mathrm{app}$ shows the same trend.

\subsection{Isothermal magnetization}

\begin{figure}[!tbp]
  \centering
  \includegraphics[width=1\linewidth]{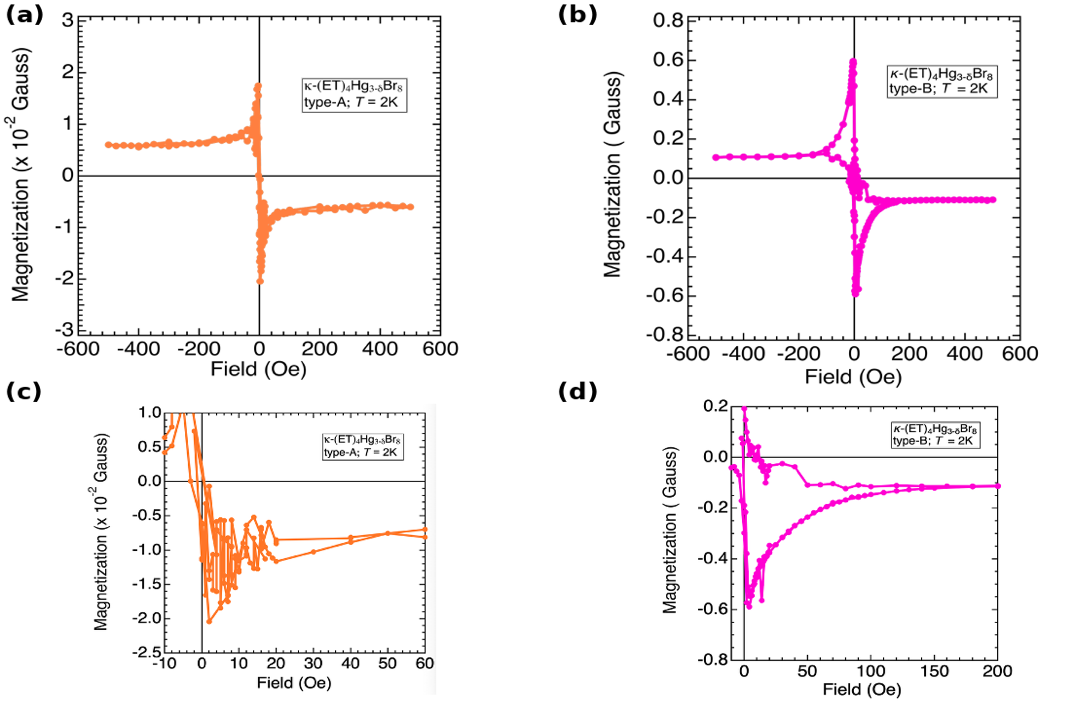}
\caption{(Color online) Magnetization loops $M(H)$ at 2~K for (a) type-A and (b) type-B crystals, and (c), (d) enlarged low-field regions. Note the different vertical scales.}
\label{fig4}
\end{figure}
Figure~\ref{fig4} shows the magnetization loops of the same two crystals at 2~K. Both show a type-II response with a minimum at a penetration field $H_\mathrm{p}$ of a few oersted and clear hysteresis due to flux pinning. The minimum of the virgin curve is $|M| \approx 0.6$~G for type-B but only $\approx 2\times10^{-2}$~G for type-A, a factor of about 30, and the high-field plateaus differ by a factor of $\sim$20. For type-B, $H_\mathrm{p} \approx 3$--5~Oe ($H_\mathrm{c1} \approx H_\mathrm{p}/(1-N) \approx 15$--25~Oe); for type-A, $H_\mathrm{p} \lesssim 2$~Oe. The $\chi(T)$ data were thus taken at fields comparable to or below $H_\mathrm{p}$. Because 2~K corresponds to different reduced temperatures, the low-field magnetization of the two crystals is expected to differ by a factor of only $\approx 1.3$ if it scales as $1-(T/T_\mathrm{c})^2$, far smaller than the observed ratio of $\approx 30$.

\section{Discussion}
Crystals from the same growth batch, distinguishable by eye through their shape, thus host superconducting states of very different quality.

The two morphologies appear to correspond to the two crystallographic forms of $\kappa$-HgBr reported by Li \textit{et al.}~\cite{Li1998}. Type-B crystals are monoclinic ($C2/c$), with lattice parameters in agreement with the superconducting monoclinic form~\cite{Lyubovskaya1987,Li1998,Sari2026companion,Sari2024Interactions}. Type-A crystals are monoclinic but pseudo-orthorhombic ($P2_1/c$, $\beta \approx 90^\circ$)~\cite{Sari2026companion}, closely related to the orthorhombic form, which was not superconducting in Ref.~\cite{Li1998} but was recently found to superconduct with a lower $T_\mathrm{c} \approx 3.5$~K~\cite{Priya2026}. Both share the same ET-layer lattice and differ in the layer stacking~\cite{Li1998,Sari2026companion}, consistent with the common facet angle and different habit (Fig.~\ref{fig1}). Since the in-plane coherence length $\xi_\parallel \approx 3$--34~nm~\cite{Lyubovskaya1987,Suzuki2022} is much shorter than typical domain sizes, twin boundaries are unlikely to lower $T_\mathrm{c}$; the difference in $T_\mathrm{c}$ rather suggests an intrinsic difference between the two forms, whose origin remains to be clarified. Domain boundaries may still reduce the shielding fraction by acting as weak links.

The EDX results further point to a lower Hg content in type-B crystals, which in the doped-Mott picture~\cite{Suzuki2022,Oike2024} would modify both $T_\mathrm{c}$ and the superfluid density; whether doping or crystal form dominates cannot be decided from the present surface-sensitive data. Earlier studies reported a partial superconducting volume at ambient pressure~\cite{Oike2015,Oike2024}, whereas full-volume crystals were reported more recently~\cite{Sari2023JPCS,Wakamatsu2022}; our type-A and type-B crystals resemble these two cases, respectively, suggesting that the reported sample dependence may be partly related to the two forms. Selecting crystals by their morphology thus provides a simple, non-destructive way to obtain phase-pure samples, which is important for experiments requiring large or multiple crystals, such as $\mu$SR, NMR, neutron scattering and specific heat.

\section{Conclusion}
We have identified two reproducible morphologies of \kHg\ crystals with markedly different superconducting responses. Elongated type-B crystals show bulk superconductivity below 4.6~K with $\sim$80\% demagnetization-corrected shielding at 2~K, whereas nearly rhombic type-A crystals show weak, incomplete shielding ($\sim$30\%) below 3.2~K; the difference persists at equal reduced temperature. The two morphologies appear to correspond to the monoclinic and pseudo-orthorhombic forms of $\kappa$-HgBr. Crystal morphology is therefore a practical proxy for superconducting quality. Measurements below 2~K and ac-susceptibility measurements at lower fields are in progress to follow the full transition of type-A crystals.

\section*{Acknowledgment}
This work was supported by JSPS KAKENHI Grant-in-Aid for Early-Career Scientists (Grant No. JP21K13885) and the JSPS Asia-Africa Core-to-Core Program (Project No. JPJSCCB20240005).

\end{document}